\documentclass[twocolumn,10pt]{article}
\usepackage[top=2.5cm, bottom=2.5cm, left=2cm, right=2cm]{geometry}
\RequirePackage{xcolor}
\usepackage[backend=biber, style=ieee, citestyle=numeric-comp, sorting=none, natbib=true]{biblatex}

\DeclareFieldFormat{labelnumberwidth}{#1\adddot}
\AtBeginBibliography{}

\usepackage{setspace}
\usepackage[colorlinks,urlcolor=blue,linkcolor=blue,citecolor=blue]{hyperref}
\expandafter\def\expandafter\UrlBreaks\expandafter{\UrlBreaks\do\/\do\*\do\-\do\~\do\'\do\"\do\-}
\usepackage{color}

\usepackage{amsmath}
\usepackage{amsthm}
\usepackage{authblk}
\usepackage{cleveref} 
\definecolor{color}{RGB}{0, 102, 204}
\hypersetup{
    colorlinks=true,
    linkcolor=black,
    citecolor=black,
    filecolor=black,
    urlcolor=black
}
\usepackage{fontawesome5}
\usepackage{forest}
\usepackage[acronym]{glossaries} 
\usepackage{graphicx}
\usepackage{hyperref}
\usepackage{lipsum}
\usepackage{multirow}
\usepackage{xurl}

\newtheorem*{definition}{Definition}
\renewcommand{\paragraph}[1]{ \noindent \textbf{#1}}

\begin{document}

\makeatletter
\renewcommand*{\@fnsymbol}[1]{%
  \ifcase#1\or 
    $\circ$ \or          % 1st \thanks symbol
    * \or          % 2nd \thanks symbol
  \else\@ctrerr\fi
}

\title{A Privacy Washing Evaluation Framework\thanks{This work has been submitted to the IEEE for possible publication. Copyright may be transferred without notice, after which this version may no longer be accessible.}}
\renewcommand\AB@affilsepx{, \protect\Affilfont}

\author[1]{Ana-Maria Cretu\thanks{The first four authors contributed equally. The remaining authors are ordered alphabetically.}}
\author[$*$,2]{Patricia Guerra-Balboa} 
\author[$*$,2]{Thorsten Strufe} 
\author[*,$\dagger$,3,4]{Carmela Troncoso} 
\author[5]{Frederik Armknecht} 
\author[6,7]{Aurélien Bellet} 
\author[8]{Robin Berjon} 
\author[3]{Asia Biega} 
\author[9]{Sébastien Gambs} 
\author[10,11]{Georgi Ganev} 
\author[12]{Johanna Gunawan} 
\author[13]{Seda Gürses} 
\author[14]{Bailey Kacsmar} 
\author[15]{Yves-Alexandre de Montjoye} 
\author[2]{Felix Morsbach} 
\author[16]{{Lucy Qin}}
\author[17]{Kris Shrishak} 
\author[18]{Hinako Sugiyama} 
\author[19,20]{Vanessa Teague} 
\author[21]{Michael Veale}
\author[22]{Rui-Jie Yew} 

\affil[1]{CISPA Helmholtz Center for Information Security}
\affil[2]{Karlsruhe Institute of Technology}
\affil[3]{Max Planck Institute for Security and Privacy}
\affil[4]{EPFL}
\affil[5]{University of Mannheim}
\affil[6]{Inria}
\affil[7]{Université de Montpellier}
\affil[8]{Supramundane Agency}
\affil[9]{Université du Québec à Montréal}
\affil[10]{University College London}
\affil[11]{SAS}
\affil[12]{Maastricht University Law \& Tech Lab}
\affil[13]{TU Delft}
\affil[14]{University of Alberta}
\affil[15]{Imperial College London}
\affil[16]{Georgetown University}
\affil[17]{OECD}
\affil[18]{University of California, Irvine School of Law}
\affil[19]{Thinking Cybersecurity}
\affil[20]{University of New South Wales}
\affil[21]{University College London}

\renewcommand\AB@affilsepx{\protect\\\protect\Affilfont}

\affil[22]{Brown University}
\affil[$\dagger$]{\textbf{Corresponding author (carmela.troncoso@mpi-sp.org)}}

\makeatother

\date{}

\renewcommand\Affilfont{\itshape\small}

\maketitle

\begin{abstract}
Privacy washing happens when an organization claims to implement measures to protect privacy while omitting potential harms that remain in spite of the measures, or are introduced by them. 
We propose a methodology to help data protection officers, regulators, researchers, and journalists recognize privacy washing, illustrated with real-world examples.
\end{abstract}

\section{Introduction}
The extensive collection and processing of personal data stemming from the embedding of data-driven technologies in our daily lives can have adverse consequences for individuals and society.
Concerns such as surveillance, discrimination, loss of autonomy, information asymmetry, and misuse of personal information have therefore become central to the regulation of data-driven technologies. 
In the European Union, the General Data Protection Regulation (GDPR) provides a central regulatory framework for addressing these risks.  
The GDPR seeks to oblige entities in charge of processing personal data to anticipate and assess privacy risks, minimize the use and processing of personal data, and to establish safeguards against the harms that may arise from its use. 
In particular, the GDPR requires organizations to implement appropriate \emph{``technical and organizational measures''} to minimize data processing (Art. 25 GDPR), particularly where it can lead to harms like physical, material, or non-material damage to individuals, including discrimination and social disadvantage, identity theft or fraud, financial loss, and damage to the reputation (Rec. 75 GDPR).
The GDPR is deliberately technology-neutral, mainly leaving it to data controllers, \emph{i.e.}, the organizations determining the purposes and means of processing, to decide which protection measures are appropriate and to argue why. 
This flexibility allows protection measures to improve as technology evolves, but it also means that those deploying a measure are the ones asserting its effectiveness (\emph{e.g.}, via a data protection impact assessment). 
Such self-evaluation might lead to the selection of ineffective protection measures that do not comply with the GDPR, or to the omission of harms that are not due to data processing, thus falling outside of the GDPR scope.

In this paper, we aim to recognize when harms arise despite the application of PETs and compliance with data protection. 
We focus on the situation in which an organization implements \textit{privacy measures} in a system to claim, explicitly or implicitly, that the privacy guarantees provided by these measures are sufficient for data protection and to establish that the system is GDPR-compliant. 
Examples of privacy measures include differential privacy, synthetic data generation, homomorphic encryption, secure multiparty computation, and other privacy-enhancing technologies (PETs).
The effectiveness of privacy measures \textit{depends on concrete deployment details}, such as their configuration or the characteristics of the deployment context. 
Thus, using them does not guarantee genuine privacy protection (and thus GDPR compliance), potentially making claims of protection vacuous. 
Moreover, privacy measures \textit{are limited in scope} as they can only constrain information flows, which mainly reduce harms in terms of the negative consequences of a privacy violation.\supercite{calo2013digital} 
Thus, even when they are correctly implemented, privacy measures might not account for residual privacy risks and broader societal harms. 
Claims based on the use of privacy measures can thus create a false sense of resolution: addressing the privacy dimension of a problem may seem to resolve any underlying issue. 
Yet, the consequences that motivate people's privacy concerns (\emph{e.g.}, discrimination or manipulation) may remain unchanged. 

For example, companies, researchers, and public authorities may emphasize the theoretical privacy benefits offered by a PET while downplaying, obscuring, or omitting its limitations and the risks that remain in the concrete deployment.\supercite{abelson2024bugs}
Such misleading deployments of privacy measures may arise unintentionally, for example because of a lack of technical expertise or a misunderstanding of the technology properties and the data on which they can be applied.
However, it may also be deliberate, with privacy measures deployed and communicated primarily to create an appearance of privacy protection, reassure users, regulators, and auditors, or legitimize data processing, for example, on personal devices, that might otherwise raise regulatory or societal concerns. 

In this paper, we refer to these practices as \textit{privacy washing}.
We are inspired by the use of \emph{``washing''} as a tactic in other fields to hide a gap between what is communicated and what is actually achieved, and by the deliberate use of that gap to gain legitimacy for otherwise objectionable actions.
For instance, \emph{greenwashing} originally referred to the practice of hotels asking guests to reuse their towels to protect the environment, while the practice mainly served to reduce laundry costs. 
The term \textit{privacy washing} has been used in the past, yet mostly informally and in a narrow manner. 
For instance, journalists have applied it to the privacy messaging of large technology companies, while the California Lawyers Association defines it as a company advertising its commitment to data protection without implementing best practices to secure and minimize the processing of personal data.\footnote{\url{https://calawyers.org/business-law/privacy-washing-what-is-it-and-how-to-stop-it-from-happening-to-your-company}}
In particular, Veale shows how the advertising industry uses confidentiality-enhancing technologies to continue intrusive processing under the guise of privacy, a practice he terms as confidentiality washing.\supercite{veale2023confidentiality} 
These accounts do not address how privacy measures themselves become the vehicle of misleading claims: through technologies mismatched to the threat, flawed implementations, meaningless parameters or protections that work as specified yet leave societal harms, such as surveillance, behavioral profiling or power asymmetries, in place. 

In this article, ten years after the adoption of the GDPR, we make the following contributions:
\begin{itemize}
\item We propose a definition of privacy washing centered on harms; 
\item We outline the stakeholders involved and the ways in which privacy washing happens;
\item We develop a methodology to help data protection officers, regulators such as data protection authorities, researchers, and journalists identify privacy washing in practice;
\item Through examples we show when privacy washing occurs in widely used services, and that it can happen \textit{even} when PETs with robust formal guarantees are deployed.
\end{itemize}

Our methodology aims to bring transparency to the impact of technology on society and the potential of privacy measures to address this impact. 
We acknowledge that, in many cases, not all harms can be addressed simultaneously and trade-offs may be inevitable. 
Nonetheless, those trade-offs must be communicated in a usable manner to the public. 
Our methodology offers a way for organizations to clearly communicate which harms are prioritized, mitigated, or left unaddressed. 
In the process, it contributes to a healthy evolution towards a safe digital society as the GDPR envisions.  

\section{Privacy washing}\label{sec:privacy_washing}

Privacy washing concerns \textit{technological systems} that process personal data from individuals and make a privacy claim in relation to the implementation of privacy measures.
We define the \textit{privacy claim} as any statement regarding the privacy protection provided by the system that appears in a communication by the operator of the system (data controller in GDPR terms), which we call \emph{launderer}.
The targets of this communication, which we call \emph{audience}, are those affected by the system's deployment. These may include the users, business partners (\emph{e.g.}, in a supply chain),  communities, regulators, government agencies, and society at large. 

We call \textit{privacy measure} any technical mechanism that helps limit the processing of personal data or information flows in a system, or the inferences that can be made from the outputs of the system, while preserving the utility of the system for a given purpose. 
Privacy measures can vary widely, depending on legal, social or technical definitions.
In this paper, we focus on PETs as a key example of privacy measures, but note that our methodology applies to all types of privacy measures. 
PETs can provide either strong, formal privacy guarantees such as encryption, differential privacy, homomorphic encryption, and secure multiparty computation, or heuristic privacy protection such as statistical disclosure control or anonymous communication.
Other examples of privacy measures include design choices such as data minimization, but also mechanisms that provide protection only towards other users in a weaker threat model, in which the system operator is trusted with the data (\emph{e.g.}, consent managers, privacy mirrors, or transparency tools).

Given a privacy claim, \textit{privacy washing} refers to the mismatch between a claim made by the launderer and the harms enabled by the system on any members of the audience--even when utilizing privacy measures. 
We say that an organization launders harms that are neither addressed by the privacy measures nor acknowledged by the claim. Thus, privacy washing primarily concerns how privacy measures and their effectiveness are communicated, and does not necessarily require a technical failure in their implementation.
Their integration in a system might be technically correct and provide useful protection to users, but washing can still happen, for instance, when laundered harms exist that the audience does not expect.
We capture the communication-oriented nature of privacy washing in the following definition inspired by previous work:\supercite{de2020concepts,veale2023confidentiality,cirucci2024oversharing}

\begin{definition}[Privacy washing]\label{def:privacy_washing}
The deceptive communication practice in which an organization declares implementing measures to protect privacy while omitting potential harms that remain or are introduced by the measures themselves.
\end{definition}

This definition covers two ways in which privacy washing can occur that we detail hereafter.  

\vspace{1mm}\noindent\textbf{Privacy washing through \emph{selective emphasis}} can occur when a launderer-provided communication about a product or service foregrounds privacy-preserving properties, mainly achieved via the use of PETs, while obscuring harms not addressed, or even introduced, by these protections.
Examples of harms include potential human rights violations (\emph{e.g.}, discrimination despite the implementation of data minimization),\supercite{KnabenhansVRSCLT26} the consolidation of market power (\emph{e.g.}, use of PETs to constrain the use of services in a way that benefits the provider),\supercite{vanGend2026Petparadox} and weakened checks and balances on government power (\emph{e.g.}, preventing audits on data processed in the encrypted domain).\supercite{veale2023confidentiality}

\usetikzlibrary{arrows.meta}
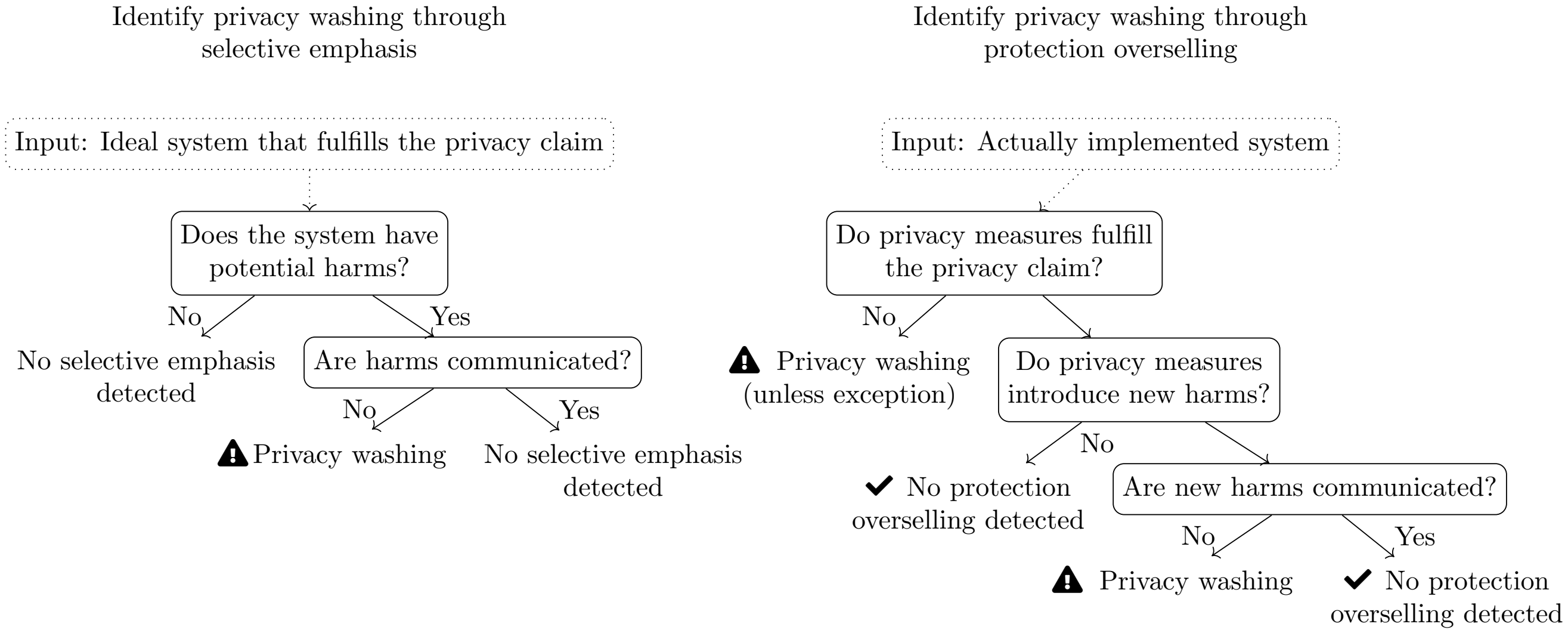
\begin{figure*}
\centering
\resizebox{\textwidth}{!}{
\begin{forest} 
  for tree={draw, rounded corners, l sep=15pt, align=center}
[ , phantom, s sep = 1cm
[ , phantom
  [Identify privacy washing through \\ selective emphasis, draw=none, dotted, 
  [Input: Ideal system that fulfills the privacy claim, edge={->, dotted, white}, draw, dotted 
    [Does the system have \\ potential harms?, edge={->, dotted}
        [No selective emphasis\\ detected, draw=none, edge={->}, edge label={node[midway,left] {No \;}}]
        [Are harms communicated?, edge={->}, edge label={node[midway,right] {\; Yes}}
            [\faExclamationTriangle\,Privacy washing, draw=none, edge={->}, edge label={node[midway,left] {No \;}}]
            [No selective emphasis \\ detected 
            , draw=none, edge={->}, edge label={node[midway,right] {\; Yes}}]
            ]
        ]
    ]
    ]
]
[ , phantom
[Identify privacy washing through \\ protection overselling, draw=none, xshift=1.5cm, calign with current 
  [Input: Actually implemented system, draw, dotted, edge={->, dotted, white}, draw, dotted, xshift=1.5cm, calign with current
    [Do privacy measures fulfill \\ the privacy claim?, edge={->, dotted}
        [\faExclamationTriangle\, Privacy washing \\ (unless exception), draw=none, edge={->}, edge label={node[midway,left] {No \;}}] 
        [Do privacy measures \\ introduce new harms?, edge={->}
            [\faCheck\, No protection  \\ overselling detected, draw=none, , edge={->}, edge label={node[midway,right] {\; No}}]
            [Are new harms communicated?, edge={->}
             [\faExclamationTriangle\, Privacy washing, draw=none, edge={->}, edge label={node[midway,left] {No \;}}]
             [\faCheck\, No protection  \\ overselling detected, draw=none, , edge={->}, edge label={node[midway,right] {\; Yes}}]
            ]
        ]
    ]
  ]
]
]
]
\end{forest}
}
\caption{High-level overview of our methodology to recognize privacy washing. 
We independently tackle selective emphasis and protection overselling. For selective emphasis, we examine an ideal version of the system, which we assume fulfills the privacy claim by abstracting away the concrete implementation of privacy measures. 
For protection overselling, we examine the real system, with its specific implementation of privacy measures, to check whether it fulfills the privacy claim and whether it introduces new harms that are not communicated.}
\label{fig:methodology}
\end{figure*}

\vspace{1mm}\noindent\textbf{Privacy washing through \emph{protection overselling}} can occur when the communication includes claims that are imprecise, or even incorrect, about the privacy properties of the system. 
Such misleading communication can happen in different flavors. 
For example, communication can include terminology that \emph{misrepresents} the protection implemented in the system, like claiming incorrectly that synthetic data provides anonymity, laundering the fact that it still allows inferences about individuals,\supercite{stadler2022synthetic} or that deterministic transformation of identifiers results in anonymous records, laundering the fact that they still enable linking and tracking.\supercite{reardon26anonymity}
Another example is the presentation of information in a \textit{vague manner}, with \textit{overtechnical language}, or even \textit{full omission}, by not providing a precise description of the privacy measures used and their integration in the system, which can launder the fact that processed data is only partially protected.

\section{Recognizing privacy washing}

In this section, we propose a methodology to recognize privacy washing. 
The methodology can be carried out by official authorities such as data protection officers within organizations (during internal audit) and data protection authorities (during external audit), by academics, journalists, and non-governmental human rights organizations conducting scientific studies or external audits, or by companies seeking to perform a self-assessment of their products and services.
We refer to those carrying out an audit as
\textit{investigators}. 

Figure~\ref{fig:methodology} illustrates our methodology, which checks for the existence of potential harms that are neither addressed by the privacy measures nor communicated. 
We consider harms including but not limited to negative consequences resulting from a privacy violation.\supercite{calo2013digital}

\vspace{1mm}\noindent\textit{Listing potentially laundered harms.} The main objective of the methodology is to assess whether there exist harms that remain unaddressed or that are only partially mitigated in a system, while the communications about this system fail to capture these limitations. To this end, the methodology first requires a list of harms that could arise from the system so that they can be assessed. We propose to base this list on a ``baseline system'' without privacy protections in which it is easier to identify potential issues compared to when not all information flows are visible.

When the baseline system has been deployed in the real world (\emph{e.g.}, as a previous release of the system under study), investigators can survey research papers and media articles for documented harms.
When there is no known deployment of the baseline system or there are no documented harms, investigators can refer to taxonomies of harm\supercite{shelby2023sociotechnical,solove2022privacyharms} or conduct interviews with users, domain experts, or human rights organizations to identify their concerns.
Investigators can use structured methods from privacy engineering and data protection practice oriented to discover harm-related issues such as threats associated with data flows,\footnote{\url{https://linddun.org}} or risks of data processing.\footnote{\url{https://www.cnil.fr/en/privacy-impact-assessments-cnil-publishes-its-pia-manual}}\textsuperscript{,}\footnote{\url{https://www.datenschutz-mv.de/static/DS/Dateien/Datenschutzmodell/SDM_V3_en.pdf}}
From the identified issues, investigators need to analyze the potential harms that can arise.
Additionally, investigators should also reflect on the reasons why the baseline system is considered undesirable or unacceptable, which likely are also related to harms the audience perceive. 

The resulting list of harms serves as a checklist for identifying both selective emphasis and overselling. Thus, to ensure that the list includes harms beyond those caused by data processing when adequate, it is important that investigators reflect on harms caused by infrastructural considerations (\emph{e.g.}, concentration of power),\supercite{vanGend2026Petparadox} system functionality (\emph{e.g.}, discrimination),\supercite{KnabenhansVRSCLT26} or surveillance increase.\supercite{veale2023confidentiality}

\vspace{1mm}\noindent\textit{Recognizing privacy washing.}
Given the harms, to recognize privacy washing through selective emphasis (Figure~\ref{fig:methodology}, left), investigators should focus on identifying harms that remain even when the system fulfills the privacy claim, because either the privacy measures do not address them or they arise as a consequence of those measures, making them inherent to the system's operation. 
To recognize privacy washing through protection overselling (Figure~\ref{fig:methodology}, right),  investigators should focus on identifying harms that arise from the design decisions or from the specific implementation of the privacy measures. 

Once the list of potentially laundered harms exists, the strategies to recognize the two types of washing are independent. Thus, investigators can tackle them in any order. 
However, we note that recognizing privacy washing through protection overselling might require an expensive and time-consuming technical analysis of the specific implementation of the privacy measures. Thus, we recommend that investigators always tackle selective emphasis first.

\vspace{1mm}\noindent\emph{Intent.} Because privacy washing is a concern regardless of whether it is intentional or not, the methodology does not attempt to establish the intent behind the deployment of privacy measures or the communication surrounding them. Such intentions are difficult to reliably ascertain from observable evidence and are not necessary to identify privacy washing. 
\vspace{1mm}

\subsection{Recognizing privacy washing through selective emphasis}

To identify potential harms that persist even if the organization delivered on all its privacy claims, investigators must consider an ``ideal version'' of the system in which the privacy measures function as intended and all claimed privacy protections are fully realized. 
By evaluating the system under this idealized condition, investigators  avoid the need to study the technical details of the implemented privacy measures such as the threat model, configuration parameters or other implementation details, making it easier to identify harms that arise from sources other than data flows hidden by the privacy measures.
This allows investigators to study whether there exist harms that are independent of the claimed privacy properties, and that could be obscured by the selective emphasis of the communication on privacy.
Such harms include those that remain present either because they are adjacent to privacy or because they are intrinsic to the system's functionality; as well as harms that may arise as a consequence of achieving the claimed privacy protections.

Investigators can then use the list of potential harms that would arise in the baseline version to understand whether the ideal system would address them all appropriately. For this, they can analyze whether any harm remains when all information flows and potential inferences associated to the privacy claim are eliminated. If any harms that are left are not communicated, this constitutes privacy washing through selective emphasis.

Additionally, while the ideal system may prevent certain harms, it can also introduce new ones. 
For example, when a system cannot be audited due to data encryption, users lose autonomy,\supercite{veale2023confidentiality} when the use of PETs to consolidate market power results in economic loss to users and beyond,\supercite{vanGend2026Petparadox} or when the system opens new attack vectors by moving computation on the device.\supercite{abelson2024bugs}
Investigators must revisit the list of potentially laundered harms to identify if any harm not present in the baseline system appears after the integration of the privacy measures. If a new harm arises that is not communicated, this constitutes privacy washing through selective emphasis.

\vspace{1mm}\paragraph{Illustrative example: Google Topics API.\footnote{\url{https://developers.google.com/privacy-sandbox/private-advertising/topics}, accessed on Oct 22, 2026.}} As part of its Privacy Sandbox, Google proposed the Topics API to replace third-party cookies for interest-based advertising in Chrome. Instead of allowing third-party cookies to track the websites a user visits, the browser itself derives a few coarse partly randomized interest topics from the user's browsing history and shares them with publishers during the page request, to be shared with advertisers. Topics API claims that ``the specific sites a user has visited are not shared across the web.''

We extract the harms from existing literature studying the corresponding \textit{baseline} system: interest-based advertising based on browsing history. For illustrative purposes, we consider a non-exhaustive selection of documented harms identified by Calo:\supercite{calo2013digital} embarrassment, economic, and market concentration harms. 
Then we assume the \textit{ideal} system: a system delivering interest-based advertisements to individuals with the high-level interest taxonomy provided by Google without disclosing browsing activity, \emph{i.e.}, preserving full confidentiality of the specific sites a user has visited. We then examine whether the baseline harms persist under this assumption.

First, the \textit{embarrassment harm} refers to the possibility that an external party obtains information about an individual that they would prefer not to disclose because it may cause embarrassment. The idealized system partially mitigates this harm by preventing the disclosure of visits to particular web pages. However, it does not necessarily eliminate the harm as the third party might still identify individuals' interest in topics (\emph{e.g.}, unwanted body and facial hair removal or adoption), which may themselves be considered embarrassing (\emph{e.g.}, body insecurities or infertility).

Second, the \textit{economic harm} concerns the possibility of manipulating consumers for commercial gain, for instance by influencing their purchasing decisions through practices they might find objectionable, or by charging them higher prices for the same products or services based on their inferred interests, without their knowledge. 
This harm remains entirely unaddressed by the ideal system as inferred topic preferences can still be exploited to implement interest-based price discrimination.
For instance, an interest in personal loans or home financing may reveal an individual's socioeconomic status, enabling differential pricing or other forms of economic discrimination. 
Consequently, even under an ideal privacy measure that completely conceals browsing activity, several documented harms associated with the fundamental functionality of interest-based advertising persist.

Since we have already recognized privacy washing, there is no need to study if the privacy measures introduce further harms. 
Nevertheless, for illustrative purposes, if we did so, we would identify the potential harm of \textit{market power concentration},\supercite{vanGend2026Petparadox} whereby the introduction of the Topics API could further consolidate Google's market power in the digital advertising industry.
Whereas previously, different companies could place their own third-party cookies and compete for access to users' data, the use of Topics would make advertisers and other market participants increasingly dependent on Google's own advertising ecosystem, thereby strengthening its competitive position.
By not disclosing these remaining harms, Google engaged in \emph{privacy washing through selective emphasis}. 

\subsection{Recognizing privacy washing through
protection overselling}\label{subsec:step2}
To establish whether harms arise due to design decisions or specific implementation choices that lead to a system providing less privacy than claimed, investigators must consider the specifics of the privacy measures. 
Such harms include those that remain present because of flows not eliminated by the implemented privacy measure, as well as harms that appear because of the specifics of the implementation.

To assess whether the privacy measures, as implemented, fulfill the privacy claim, we propose that investigators analyze the system from two complementary angles. The first angle inspects aspects related to \emph{high-level decisions} made when choosing the privacy measure, such as whether the privacy measure corresponds to the threat model, whether the choice of parameters leads to meaningful privacy, or whether the evaluation framework used to assess privacy protection is adequate. The second angle assesses aspects related to the \emph{concrete implementation}, such as whether the implementation corresponds to the design or breaks any assumption in the analysis.
Although we present these aspects as separate, they are naturally not independent. Thus, their analysis might result in overlapping conclusions regarding privacy washing. We consider this redundancy a strength of the methodology.

\vspace{1mm}\noindent\textit{Pre-requisite.} Assessing whether the implemented measures fulfill the privacy claim requires sufficiently detailed descriptions of the system and the privacy measures it implements, and any evidence provided to support the privacy claim. 
Without this information, investigators cannot reason about how the privacy measures affect information flows, or how their integration might mitigate or introduce harms. 

\vspace{1mm}\noindent\textbf{Privacy washing due to inadequate high-level decisions.} High-level decisions can fundamentally shape the privacy protection that a measure can provide. We provide guidelines to assess the impact of decisions that, based on our experience, can greatly influence whether particular harms arise or are mitigated.

\vspace{1mm}\noindent\textit{Privacy washing through threat model mismatch.} Privacy measures can only protect against attacks by adversaries within their threat model. Investigators should identify the specific adversaries against which the organization claims protection ( (\emph{i.e.}, the threat model considered based on the privacy claims made).
When the privacy claim does not state a threat model (\emph{e.g.}, only a vague and broad claim such as ``protects privacy''), investigators should consider all relevant adversaries with the strongest possible capabilities, by referring to privacy attack taxonomies or soliciting the help of a security expert. Then, investigators should assess whether the threat model of the measure covers all the adversaries the system should protect from according to the claim. If this is not the case, privacy harms persist and there is privacy washing due to protection overselling. We discuss three examples.

First, \textbf{Apple Maps}\footnote{\url{https://www.apple.com/privacy/features/}, accessed on Oct 22, 2026.} is an app installed by default on Apple devices to help users get directions and find places. Apple Maps associates all data sent to Apple with random identifiers that reset over time rather than with the user's account, so that ``Apple doesn't have a profile of [user] movements and searches.'' It also fuzzes the location from which a search originates within 24 hours to prevent that locations  ``give away your identity.'' Apple is the adversary against which the organization claims protection. The implied threat model is an honest-but-curious adversary, meaning that even with access to the data, Apple cannot construct profiles or re-identify the user.
We analyze the description of the privacy measures to identify whether they protect against Apple as an honest-but-curious adversary. Since the requests reach Apple's servers alongside the device's IP address (which is a persistent identifier for many users), resetting identifiers does not prevent Apple from constructing user profiles. Second, fuzzing the origin but not the destination also does not prevent Apple from re-identifying users, since a single trip between home and work can be enough to single out a person. 
Thus, Apple overstates (in two instances) the protection it provides against itself as an adversary. Given the user profiles, harms such as embarrassment, discrimination, and marketing manipulation can arise, similar to the Google Topics case analyzed above. Since these harms do not appear in the communication, this can be considered a case of privacy washing.

Second, \textbf{Clio},\footnote{\url{https://www.anthropic.com/research/clio}, accessed on Dec 8, 2026.} at the time of writing called Anthropic Insights, is a system developed by Anthropic to give access (\emph{e.g.}, to internal teams or external researchers) to aggregated Claude usage data.
Clio claims to extract aggregated insights that ``do not contain or reveal any private user information.''
To achieve this goal, it implements a defense-in-depth approach that extracts topics from each conversation with an LLM while removing PII, clusters the topics, discards clusters containing too few conversations or originating from too few unique accounts, summarizes the remaining clusters with an LLM, and uses an LLM auditor to filter out summaries containing private information.
At launch, the privacy claim did not state specific adversaries against which the defense was effective.
Therefore, we would consider both passive adversaries, who only observe the published insights, and active adversaries, who poison conversations to leak sensitive information from another user's conversation.\supercite{annamalai2026cliopatra}
De-identification, generalization, and aggregation via LLMs can, in principle, prevent passive adversaries.
But since LLMs remain vulnerable to prompt injections, the possibility of active adversaries poisoning conversations with prompt injections cannot be excluded.
This can enable harms arising from the disclosure of private user information, such as embarrassment or financial losses, if an active adversary retrieves medical diagnoses or secret API keys from a user who believed that anything shared in the chat would remain confidential because of the privacy claim.
After researchers demonstrated this vulnerability in a replica of the system, Anthropic dismissed the attack as impractical and did not implement any mitigation for prompt injection.\supercite{annamalai2026cliopatra} We thus determine there exist privacy washing. 

Finally, \textbf{Rhino Health}\footnote{\url{https://docs.rhinofcp.com/introduction-to-the-rhino-federated-computing-platform-fcp/the-rhino-federated-computing-platform-fcp}, accessed on Dec 8, 2026} is a company that provides a federated learning (FL) platform to enable health institutions to collaborate in running analytics and training models without centralizing patient data.
Consider a hypothetical customer that uses only the FL functionality and claims that it preserves privacy. Given the generality of the claim, investigators would need to consider both the server and participants as potential adversaries, with a wide range of goals such as reconstructing patient data or membership inference, and capabilities such as honest-but-curious and malicious. FL alone does not provide formal privacy guarantees as it is well-documented that the trained model and the updates exchanged during training can reveal whether a patient's record was used in training and even allow its partial reconstruction. Thus, FL primarily protects against the server directly accessing the raw patient data held by participating hospitals. This is a strict subset of the threats covered by the customer's broader claim, which implied that neither the server nor other hospitals can learn private information about a hospital's patients. Consequently, harms such as embarrassment and market manipulation would persist. We would therefore identify privacy washing through threat model mismatch.

\vspace{1mm}\noindent\textit{Privacy washing through lack of protection evidence.} The protection a privacy measure provides depends on its concrete instantiation. Investigators should examine the evidence provided by the organization to support its privacy claim beyond the description of the privacy measures. The evidence can consist of either a formal privacy analysis or an empirical privacy audit. Formal guarantees can be vacuous when using inadequate parameters (\emph{e.g.}, a differentially private algorithm that uses a very large $\epsilon$). Thus, if the evidence relies solely on a formal analysis, investigators should analyze the protection in practice under the system configuration, such as through an empirical privacy audit. If the evidence consists of an empirical audit, investigators should verify that the evaluation simulates a worst-case adversary that exploits all available information (\emph{e.g.}, uses state-of-the-art attack methods within the threat model), that the privacy metrics capture worst-case privacy leakage,\supercite{ganev2025inadequacy} and that the privacy claim correctly reflects the risk of a privacy violation. Further, if there are harms arising from information flows not considered in the  protection analysis and not appearing in the communication, there is privacy washing.

For example, \textbf{Apple's Quick Type}\footnote{\url{https://www.apple.com/privacy/docs/Differential_Privacy_Overview.pdf}, accessed on Dec 8, 2026} predictive keyboard learns popular new words and emoji from what users type. It uses local differential privacy (DP) so that Apple ``can never reproduce the true data'' and can ``learn about the user community without learning about individuals in the community.'' In addition to local DP, Apple removes user identifiers and IP addresses so that multiple records of the same user cannot be grouped together. Apple's documentation gives a privacy budget of $\varepsilon$=4 per user and day, renewed daily, a choice considered moderately private in the DP community. We therefore do not detect privacy washing. If Apple did not remove user identifiers and IP addresses, it would be able to piece together multiple records to the same user such that the per-user budget would accumulate over time. This could allow Apple to infer individual user preferences such as preferred skin tone. Consequently, the associated potential harms, such as skin-color-based discrimination, would not be adequately prevented, and we would identify this as an instance of privacy washing.

\vspace{1mm}\noindent\textit{Privacy washing through unaddressed emerging harms.} As in selective disclosure, harms that were not in the baseline system can arise due to the specific choices made in the privacy measure design. %that were not in the baseline system. 
Specifically, those harms that could be avoided or mitigated by a different design (including the choice of privacy measure, parameters, or implementation). Here, investigators should examine the trade-offs introduced by the specific design of the privacy measures, whether there are any potential harms associated with these trade-offs, and whether these harms are communicated. Examples of common trade-offs of privacy measures include additional computational costs (\emph{e.g.}, leading to accessibility harms) and utility losses (\emph{e.g.}, inaccurate decision-making leading to economic loss).

For example, we consider the \textbf{US Census 2020 release.}\footnote{\url{https://www.census.gov/data/tables/2024/dec/2020-census-ppmf.html}}
After an internal reconstruction attack showed that its traditional disclosure avoidance did not protect respondents, the US Census Bureau became the first statistical agency to protect a full census with DP. 
Yet, experts found that the noise added with DP greatly affected the accuracy of counts relating to small communities and towns, such as American Indian, Alaska Native, and Native Hawaiian areas, which depend upon an accurate count for resource allocation.\supercite{gregg2023new}
While the US Census Bureau communicated the differential accuracy impact on small communities, it can also be argued that the communication lacked enough information for the average consumer regarding its consequences.

\vspace{1mm}\noindent\textbf{Privacy washing through implementation issues.}
In all the above cases, privacy washing can be unequivocally determined: the overestimation of protection due to decisions on the design of the system results in a deceiving communication.
Deception can also arise when the design and its configuration provide the claimed protection, but the actual implementation fails to conform to the design, (\emph{e.g.}, due to errors or discrepancies with the design, or unmet assumptions underlying the protection guarantees). Such cases may result from lack of expertise, negligence in testing, or because a problem is difficult to diagnose given state-of-the-art knowledge.

Software systems commonly contain bugs, some of which may compromise their privacy guarantees. Following our definition strictly, these would be considered privacy washing. However, if the mere existence of implementation errors were sufficient to say that privacy washing occurs, our methodology would risk raising a substantial number of alarms in cases in which these could not have reasonably been avoided. This would undermine the reliability of our assessment.

Whether an implementation error constitutes privacy washing should therefore be assessed on a case-by-case basis. Relevant considerations for this analysis include the care taken to prevent such errors, the diligence with which they are addressed once discovered, and whether the discrepancy was exploited as a deceptive practice or resulted from an honest mistake that could not have been avoided with more knowledge or better testing.
For example, we would typically consider a system that was vibe-coded, advertised as privacy-preserving, and released without meaningful testing, to be a potential instance of privacy washing. The same would apply to an unmaintained system whose developers fail to address privacy-related errors after they have been identified. By contrast, we would not ordinarily classify a system as privacy washing merely because it provides weaker privacy guarantees than expected due to an implementation error in a widely used open-source cryptographic library.

In conclusion, selling one privacy-preserving algorithm while implementing another can constitute a particularly harmful form of privacy washing. However, systematically detecting such discrepancies is challenging, and distinguishing deliberate deception, negligent implementation, and unavoidable implementation errors, requires substantial contextual judgment. 
Investigators must remain alert to identify potential suspicious discrepancies between a system's stated privacy guarantees and its actual implementation.

For example, \textbf{Microsoft Recall}\footnote{\url{https://blogs.windows.com/windowsexperience/2024/09/27/update-on-recall-security-and-privacy-architecture/}} was introduced in 2024 as a default feature for Windows~11 Copilot+ PCs. To let users explore everything they have seen on their PC, Recall takes a screenshot of the screen (a \emph{snapshot}) every few seconds and stores it locally, in encrypted form, together with information derived from it. Microsoft states that ``services that operate on snapshots and associated data are isolated'' in a secure enclave, and that data can only leave the enclave at the user's request. Implicitly, the claim is that Recall protects the user's screen history from unauthorized access. At launch, however, the implementation did not match this claim: only the snapshots were encrypted, while the text extracted from them was stored in a plaintext database readable without administrator rights.\footnote{\url{https://doublepulsar.com/recall-stealing-everything-youve-ever-typed-or-viewed-on-your-own-windows-pc-is-now-possible-da3e12e9465e}} This left users vulnerable to embarrassment harm from the exposure of their data to any user of their PC. Since Microsoft overhauled the security of the system following the discovery of this and other vulnerabilities, we would not classify Recall as an instance of privacy washing through implementation issues.

Other examples of privacy washing through implementation issues include using implementations of DP that break formal privacy guarantees due to well-known vulnerabilities like estimating data bounds directly from the data\supercite{stadler2022synthetic} or not accounting for floating point vulnerabilities, such as Apple's DP implementation on macOS Sonoma 14.2 and Sequoia 15.6.~\supercite{chourasia2026auditing}

\section{Takeaways}
The use of privacy measures, in particular PETs, is being normalized across industry, government, and research. While these mechanisms have great potential to reduce harms emerging from information collection and processing, they are not guaranteed to genuinely serve the GDPR's objectives. Moreover, privacy measures might not fully mitigate the harms stemming from the deployment of a system, and can themselves create new harms. We argue that, when attention is drawn to the integration of a privacy measure as ``proof'' of privacy and compliance, without addressing remaining or emerging harms, \emph{privacy washing} happens.

We propose a methodology for recognizing the occurrence of privacy washing. Using our methodology in several real-world deployments, we show that privacy washing is not merely a theoretical concern but a concrete threat that occurs regularly in the products and services people use every day. 

Our proposal is a first step towards systematic assessment. More research is needed to develop robust methods to implement the different steps. Our methodology requires specific privacy claims and information about the privacy measures implemented. To enable detection of privacy washing at scale, technical and methodological advances must be accompanied by regulatory mandates that prevent organizations from withholding relevant and necessary information that would hinder the application of the methodology. This may include the exact values of the privacy parameters (\emph{e.g.}, the privacy budget $\epsilon$), a precise description of the mechanisms, and most critically the implementation itself and updates to it. 

Even when our methodology does not identify privacy washing, this cannot be taken as a guarantee that the system is harmless. The methodology is only effective with respect to the harms studied; other harms may have been overlooked or may become apparent only after the technology has been deployed over an extended period (\emph{e.g.}, as new attacks emerge).
Our methodology should therefore not be used as a badge of safety for a technology, but as a tool to assess existing cases, and push systems towards increased transparency and conscious analysis of the harms associated with technological deployments.

Finally, we note that most of the systems we analyzed used sophisticated PETs with robust formal guarantees, yet still exhibited privacy washing. This highlights that PETs are not a silver bullet for data protection: they are necessary to build a safe digital society but their adoption is not always sufficient to prevent all potential harms, and their use cannot be taken as a direct seal of GDPR compliance. 

\section{Acknowledgments}
This article is a result of the collaboration and group discussions at the Dagstuhl Seminar 25112 ``PETs and AI: Privacy Washing and the Need for a  PETs Evaluation Framework.'' Kris Shrishak did the work while working at Enforce in the Irish Council for Civil Liberties.

\printbibliography

\end{document}